\documentclass[12pt]{article}
\usepackage[margin=1in]{geometry}
\usepackage{amsmath}
\usepackage{amsfonts}        % les fonts necessaires pour bien rendre les maths
\usepackage{amssymb}
\usepackage{amsbsy}
\usepackage{mathrsfs}
\usepackage{epsfig}      % importer des figures en fichier .eps
\usepackage{color}       % texte en couleurs

\usepackage{graphicx}
\usepackage[colorlinks=true,linkcolor=blue,citecolor=blue,urlcolor=blue]{hyperref}
\usepackage{caption}
\newlength{\TZ}
\DeclareFontFamily{OT1}{pzc}{}
\DeclareFontShape{OT1}{pzc}{m}{it}{<-> s * [1.200] pzcmi7t}{}
\DeclareMathAlphabet{\mathpzc}{OT1}{pzc}{m}{it}
\newcommand{\BEQ}{\begin{equation}}     % Gleichungen Anfang ..
\newcommand{\BEA}{\begin{eqnarray}}
\newcommand{\BD}{\begin{displaymath}}
\newcommand{\EEQ}{\end{equation}}       % .. und Ende
\newcommand{\EEA}{\end{eqnarray}}
\newcommand{\ED}{\end{displaymath}}
\newcommand{\demi}{\frac{1}{2}}         % Bruch 1/2
\newcommand{\tw}{t_w}                   % temps d'attente 

\newcommand{\appsektion}[1]{\setcounter{equation}{0}\setcounter{subsection}{0}
\section*{Appendix. #1}
\renewcommand{\theequation}{A.\arabic{equation}}
              \renewcommand{\thesection}{A}
              \renewcommand{\thefigure}{A\arabic{figure}}\setcounter{figure}{0} }
\catcode`\@=11
\def\numberbysection{\@addtoreset{equation}{section}
        \def\theequation{\thesection.\arabic{equation}}}
\numberbysection                        % si l'article est un Lettre, il vaut mieux enlever ceci

\definecolor{gruen}{rgb}{0,0.625,0}       % semble une solution pour obtenir un vert assez sombre
\definecolor{rot}{rgb}{0.75,0,0}          % essai pour obtenir un rouge sombre
\definecolor{blau}{rgb}{0,0,0.75}         % essai pour obtenir un bleu sombre
\definecolor{casta}{rgb}{0.45,0.20,0}     % essai pour obtenir un brun plus fonce que le `brown' standard (de `castanho')
\definecolor{gelb}{rgb}{0.825,0.725,0.0}  % essai pour obtenir un jaune nettement plus fonce que `yellow'

\begin{document}

\begin{titlepage}

\vskip 1.5 cm
\begin{center}
{\LARGE \bf Logarithmic ageing in a constrained asymmetric exclusion process}
\end{center}

\vskip 2.0 cm
\centerline{{\bf Ali Zahra}$^{a,c}$ and
{\bf Malte Henkel}$^{a,b}$}

\vskip 0.5 cm
\centerline{$^a$Laboratoire de Physique et Chimie Th\'eoriques
(CNRS UMR 7019),}
\centerline{Universit\'e de Lorraine Nancy, B.P. 70239,
F -- 54506 Vand{\oe}uvre-l\`es-Nancy Cedex, France}

\vspace{0.5cm}
\centerline{$^b$Centro de F\'{i}sica Te\'{o}rica e Computacional,
Universidade de Lisboa,}
\centerline{Campo Grande, P -- 1749-016 Lisboa, Portugal}

\vspace{0.5cm}
\centerline{$^c$Laboratoire de Physique Th\'eorique de la
Mati\`ere Condens\'ee (CNRS UMR 7600),}
\centerline{Sorbonne Universit\'e, 4 Place Jussieu,
F -- 75252 Paris Cedex 05, France}

\vspace{0.5cm}

\begin{abstract}
An one-dimensional asymmetric exclusion process is studied on a ring in which
the exchange of the occupations of two neighbouring sites is allowed only when
the site immediately behind them is empty. Below half-filling and with a
forward bias, the system phase-separates into jams that coarsen
\emph{logarithmically}, the typical jam size growing as
$\ell(t)\sim(\ln t)^{1/2}$.
The two-time autocorrelation does not obey the usual $t/\tw$ scaling
but collapses onto a single master curve when expressed through the ratio of
coarsening lengths $\ell(t)/\ell(\tw)$, i.e. through $(\ln t/\ln\tw)^{1/2}$. 
These observations are accounted for in an effective model in which jams are
particles carrying a mass $m$ that coalesce at a rate decreasing
super-exponentially with $m$, $\Gamma(m)\sim q^{-m(m-1)/2}$. This form is
suggested by a height representation of the stationary measure and is
established for an isolated jam by exact bounds on its mean opening time. 
The effective model reproduces the observed law $\ell(t)\sim(\ln t)^{1/2}$.
The autocorrelation exponent is estimated as $\lambda=0.65(3)$ from the scaling
of the autocorrelation plateaus.  
\end{abstract}
\end{titlepage}

\setcounter{footnote}{0}

%%%%%%%%%%%%%%%%%%%%%%%%%%%%%%%%%%%%%%%%%%%%%%%%%%%%%%%%%%%%%%%%%%%%%%%%%%%%%%%%%%%%%%%%%%%%%%%%%%%%%%%%%%%%%%%%%%%%%%%%%
\section{Introduction and model} \label{sec:1}
%%%%%%%%%%%%%%%%%%%%%%%%%%%%%%%%%%%%%%%%%%%%%%%%%%%%%%%%%%%%%%%%%%%%%%%%%%%%%%%%%%%%%%%%%%%%%%%%%%%%%%%%%%%%%%%%%%%%%%%%%
In studies of non-equilibrium dynamics of many-body systems, 
investigations of their ageing behaviour \cite{Stru78} continue to yield conceptual progress and insight. 
While many early studies of ageing were carried out for disordered
systems such as spin glasses \cite{Arce22,Vinc24} ageing can arise as well in systems without disorder \cite{Godr02}, 
at it is sufficient to quench a system away from some (typically disordered) 
initial state into the phase-coexistence region
or onto some critical point to initiate an ageing behaviour, e.g. \cite{Cate00,Cugl03,Giam16,Sieb25}. 
Formally, following the classic work of Struik \cite{Stru78}, 
{\em physical ageing} is defined via the properties \cite{Henk10}: 
(I) slow dynamics (more old systems evolve more slowly), 
(II) absence of time-translation-invariance (since ageing occurs far from equilibrium),
(III) dynamical scaling (which will be in the focus of this work). 
Recently, it was understood that, 
at least in situations when the time-dependent length scale $\ell(t)\sim t^{1/z}$ grows algebraically,  
the entire phenomenology of ageing can be recovered from the requirements of 
(A) dynamical scaling and (B) a suitably generalised time-translation-invariance \cite{Henk25c}. 

Algebraic growth is not always realised, however. In spin glasses, the slow dynamics is commonly attributed 
to a complex free-energy landscape with a multitude of metastable states, separated by barriers which grow 
with the size of the region to be rearranged \cite{Meza87,Cate00,Arce22,Vinc24}. 
In the {\em droplet picture} \cite{Fish88}, a region of linear size $\ell$ must overcome a barrier 
$B(\ell)\sim\ell^{\psi}$, so that thermally activated 
growth only gives $\ell(t)\sim\bigl(T\ln t\bigr)^{1/\psi}$. 
An easily accessed observable such as the two-time auto-correlator $C(t,\tw)$ should generically depend on 
$\ell(t)/\ell(\tw)$. 
In situations described by the droplet picture, it follows that $C(t,\tw)=\mathscr{C}\bigl(\frac{\ln t}{\ln\tw}\bigr)$,  
rather than depending on $t/\tw$. The same {\em activated dynamical scaling} 
is expected for domain growth in random-field systems \cite{Huse85}. Equivalently, the relaxation proceeds through 
a hierarchy of widely separated time-scales, each of which is associated with the escape from a certain class of 
metastable states \cite{Bouc92,Cugl94}. Activated scaling is hard to test, though: the barriers stem from quenched 
disorder and frustration, the barrier exponent $\psi$ is difficult to access independently, and a logarithmic growth law 
only gives numerical access to a narrow range of length scales.

Quenched disorder is not necessary, however, to produce such slow dynamics. 
The slow dynamics of glassy systems
can often be mimicked via kinetically constrained systems, which go back at least to the celebrated Kob-Andersen model
\cite{Kob1993,Cate00,Rito03,Garr11} 
where the motion of each particle becomes progressively blocked by its neighbours 
and may slow down considerably the dynamics. 
Models of this kind capture essential aspects of the paradigmatic glassy scenario: 
liquid-like with with disordered configurations and solid-like with arrested dynamics. 
Such kinetic constraints naturally arise in many contexts, 
including random sequential adsorption \cite{Evan1993}, porous media \cite{Gonc11,Card23}, 
driven transport of extended particles, notably ribosome transport \cite{Schu1997,Chou11}, 
systems of cold-atom Rydberg gases \cite{Lesa13,Vala16} 
or certain cellular-automata models of traffic flow 
where a vehicule can only advance if a sufficiently large forward gap is free \cite{Nage1992}. 
{In the East model \cite{Jack91}, for instance, the directed character of the constraint leads to a 
hierarchical relaxation and to an anomalously slow coarsening, with barriers which grow logarithmically with the 
domain size \cite{Soll99}.}

%{\color{gruen} %%MH je deplace ce paragraphe 
%Previous studies of the exclusion process considered in this work concentrated on its stationary state, 
%where long-range correlations \cite{Gros25} and a mixed-order phase transition \cite{SZmixed} were established. 
%Its relaxation towards stationarity is the subject of the present work: below half-filling and for a forward bias, 
%it turns out to be so slow that it can be analysed as an ageing phenomenon.
%}

Here, we shall study the dynamics of the {\it {\sc gsz}-model} \cite{Gros25} 
(which in turn is a special case of a more
general kinetically constrained model studied in \cite{Helb99}): 
consider a set of $n$ particles on a lattice of $L$ sites. 
Each site $i$ is characterised by an occupation number  $\tau_i\in\{0,1\}$. 
The update exchanges the occupations of the
bond $(i,i{+}1)$ provided the lattice site $i{-}1$ is empty. Since exchanging equal
occupations does nothing, the dynamics reduces to the three-site reactions
\begin{equation} 
  0\,1\,0 \;\xrightarrow{\,q\,}\; 0\,0\,1,
  \qquad
  0\,0\,1 \;\xrightarrow{\,1\,}\; 0\,1\,0,
  \label{eq:moves}
\end{equation}
where the {\em forward} (right-moving) reaction has rate $q$ and the {\em backward} (left-moving) 
reaction has rate one. 
Equivalently, a particle hops right at rate $q$ if both
neighbours are empty, and left at rate $1$ if the two sites to its left are empty. 
Previous work on the {\sc gsz}-model investigated both its stationary
properties and its relaxation dynamics, revealing long-range correlations
and slow, glassy coarsening \cite{Gros25}.
At half filling, $\rho=n/L=\tfrac12$, an exact analysis of the stationary
measure established a mixed-order phase transition at $q=1$, separating
a fluid phase for $q<1$ from a clustered phase for $q>1$ \cite{SZmixed}.
The relaxation dynamics of the {\sc gsz}-model depend on both the
density and the bias. Above half filling, $\rho>\demi$, the configuration
space splits into disconnected ergodic components \cite{Gros25,SZmixed}.
Below half filling, stationary fluctuations are expected to belong
to the Kardar-Parisi-Zhang universality class for $q<1$ and to the
Edwards-Wilkinson universality class for $q=1$
\cite{Gros25,Krie10,Spoh17}.
The special case $q=0$ corresponds to facilitated TASEP after
particle-hole exchange \cite{Basu09,Gros25}.

In the present work, we focus on relaxation below half filling,
$\rho<\demi$, with a forward bias, $q>1$.
We show that this regime exhibits the characteristic features of
physical ageing: slow dynamics, broken time-translation invariance
and dynamical scaling \cite{Stru78}.

Since for a move to the right, the site directly behind the particle must be empty, the constraint is directional.
An isolated particle drifts to the right, but the leading
particle of any cluster with at least two particles is frozen: it cannot hop right because the site behind it
is occupied. A cluster can therefore lose particles only from its trailing edge,
one at a time and at rate one, while its front is pinned. This ``fast in, slow
out'' asymmetry is the origin of the slow dynamics in the {\sc gsz}-model. 
When the rates (\ref{eq:moves}) are inserted into a master equation, 
this gives a markovian dynamics which is simulated exactly with an event-driven kinetic Monte Carlo scheme. 
The ageing in  this model is studied by monitoring the coarsening length 
\BEQ \label{eq:ell}
\ell(t)=n/N_{\rm cl}(t),
\EEQ
with $N_{\rm cl}(t)$ being the number of clusters (maximal number of blocks of consecutive occupied sites), 
and also the normalised two-time autocorrelation
\begin{equation}
  C(t,\tw)=\frac{\tfrac1L\sum_i\langle\tau_i(t)\tau_i(\tw)\rangle-\rho^2}
                {\rho-\rho^2},
  \qquad C(\tw,\tw)=1 .
  \label{eq:C}
\end{equation}
In particular, we shall study the implications of the kinetic constraints present in (\ref{eq:moves}) 
on the ageing behaviour. 
We shall find that they produce precisely the barrier structure of the droplet picture, 
without any disorder. The behaviour of the {\sc gsz}-model can be understood in terms of an effective model formulated
in terms of jams made from $m$ particles. 
A compact jam of $m$ particles can only move by first opening up, through an activated 
process whose rate scales as $q^{-m(m-1)/2}$. This rate follows from the exact stationary measure at
half-filling \cite{SZmixed}, which applies locally since a jam together with the empty sites next to it
forms a half-filled segment.
As we shall see, the bias $q>1$ (more precisely $1/\ln q>0$) 
therefore plays the r\^ole of an inverse temperature and, since the length of a compact jam equals 
its mass, the barrier exponent\footnote{This means that the barriers grow much more fast than in the East model.} 
is $\psi=2$, which gives  $\ell(t)\simeq\bigl(2\ln t/\ln q\bigr)^{1/2}$. 
Therefore, the {\sc gsz}-model provides a disorder-free realisation of 
activated dynamical scaling, in which the barrier exponent can be derived exactly instead of being fitted. 
Moreover, since the jam masses $m$ are integers, the barriers are discrete and the associated time scales are widely 
separated. Long-lived configurations of frozen jams then play the role of the metastable states of a spin glass, 
and the dynamics proceeds through a sequence of quasi-stationary plateaus, interrupted by rare activated events 
in which the lightest jams dissolve. These are not stationary states in the proper sense, since the stationary 
measure of a finite ring is unique, but transient states whose lifetimes grow without bound with the jam mass.

This work is organised as follows. 
In section~\ref{sec:2}, we begin with a qualitative presentation of the slow
dynamics of the {\sc gsz}-model and the characteristic logarithmic time-dependence of its fundamental length 
$\ell(t)$. This is followed in section~\ref{sec:3} by a phenomenological scaling analysis of the
two-time auto-correlator which confirms this logarithmic ageing. 
We also extract an estimate for the auto-correlation exponent $\lambda$ from 
an adaptation of the novel method of the scaling of the heights $C_{\infty}$ of the plateaus of the auto-correlator.
Section~\ref{sec:eff} presents our analytical arguments on the basis of an effective modelling of the jams which 
form during the dynamics and in section~\ref{sec:5} we conclude. An appendix provides technical details of the
analytic calculations.

%%%%%%%%%%%%%%%%%%%%%%%%%%%%%%%%%%%%%%%%%%%%%%%%%%%%%%%%%%%%%%%%%%%%%%%%%%%%%%%%%%%%%%%%%%%%%%%%%%%%%%%%%%%%%%%%%%%%%%%%%
\section{Phase-separation and logarithmic coarsening} \label{sec:2}
%%%%%%%%%%%%%%%%%%%%%%%%%%%%%%%%%%%%%%%%%%%%%%%%%%%%%%%%%%%%%%%%%%%%%%%%%%%%%%%%%%%%%%%%%%%%%%%%%%%%%%%%%%%%%%%%%%%%%%%%%

%======================================================================================================================%%
\begin{figure}[t]
  \centering
  \includegraphics[width=\textwidth]{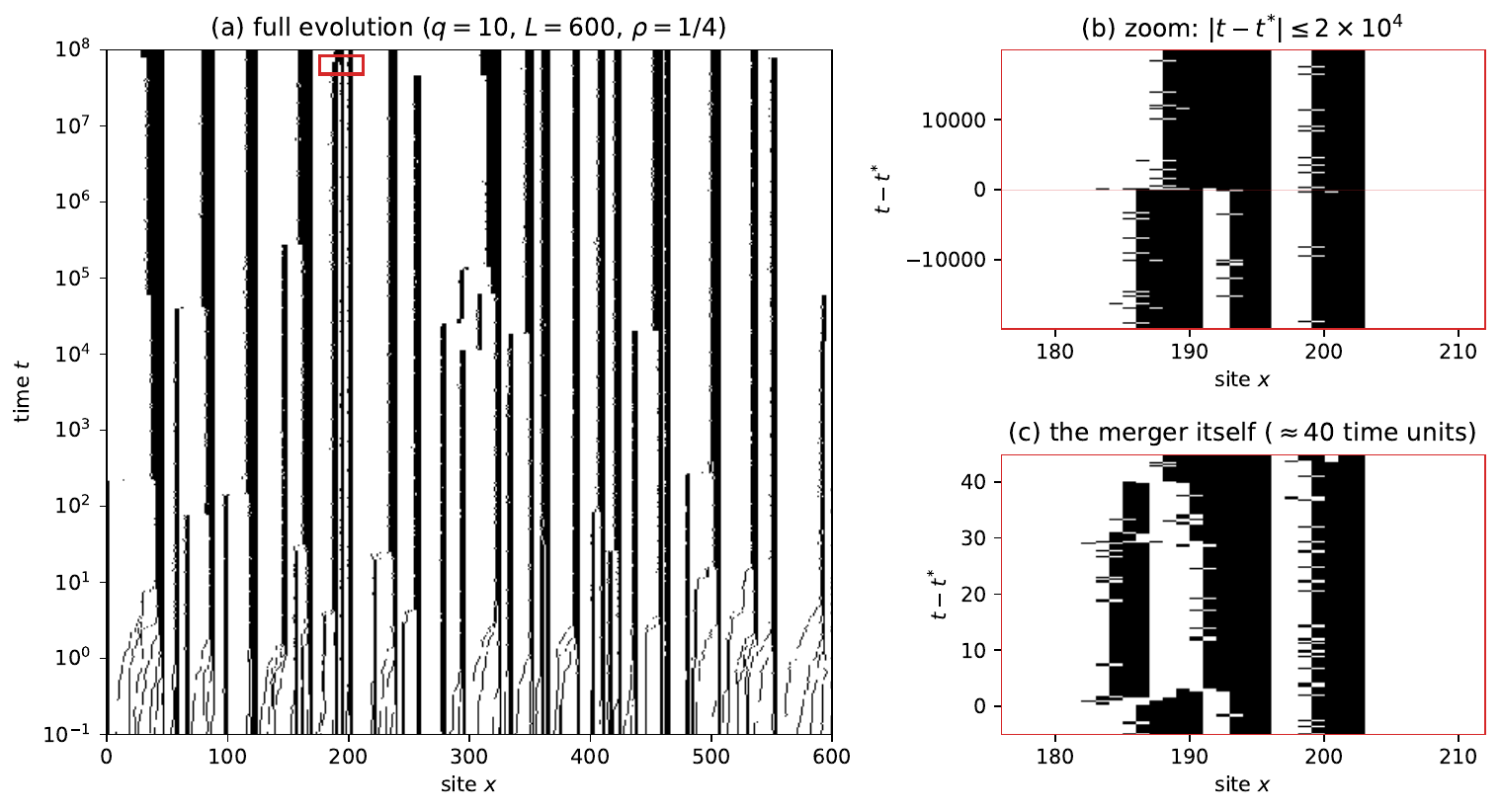}
  \caption{(a) Time-space evolution of the particle trajectories for $L=600$,
  $\rho=1/4$, $q=10$, with time increasing upward on a logarithmic scale,
  from $t=10^{-1}$ to $t=10^{8}$. The
  initially homogeneous configuration coarsens into long-lived, nearly immobile
  jams, visible as vertical stripes. Diagonal trajectories correspond to
  particles in the drifting dilute gas, which are eventually absorbed by the
  jams. Smaller jams gradually dissolve, feeding the growth of larger ones and
  producing a continuing coarsening process.
  {(b) Magnification, on a linear time scale, of the region marked in (a),
  around the time $t^{*}\simeq 6.34\times 10^{7}$ 
  at which a jam of mass $5$ merges with the jam of mass $3$ ahead of it.
  Before and after the event the jams are frozen, apart from fluctuations of their edges.
  (c) Further magnification of the merger: the jam opens up, its front particles advance to the jam ahead
  while its rear part briefly steps backwards. Only after about $40$ time units a single jam of mass $8$ is formed.}}
  \label{fig:spacetime}
\end{figure}
%======================================================================================================================%%

Essential qualitative features of the {\sc gsz}-model become apparent from a time-space diagramme, as shown in 
figure~\ref{fig:spacetime}, where the time-axis is logarithmic. 
Since $q>1$, there is a preferential mouvement of the particles to the right. In this example, 
starting from an initially random configuration of particles, we observe in figure~\ref{fig:spacetime}a, 
after a short transient time where individual particles can still move essentially independently, 
the particles quickly organise into compact jams that are essentially frozen in place 
(visible as the vertical stripes of figure~\ref{fig:spacetime}a), immersed in a dilute gas of drifting particles that
are absorbed at the trailing edges of the jams. 
Small jams disappear and merge to form larger ones. the process slows down dramatically as the jams grow: the
long-time evolution consists of rare events in which a jam detaches and is absorbed by the jam ahead of it. 
A certain configuration of large jams is quasi-stationary and moves only occur with increasing rarity.
This kind of behaviour should be considered as the kinetic analogon 
of the many local minima in the complex energy landscape of spin glasses.
Figures~\ref{fig:spacetime}b and~\ref{fig:spacetime}c consider one such rare event in magnification, between
$x\approx 185$ and $x\approx 195$. 
A jam of mass $5$, formed at $t\approx 10^{2}$ (as can be seen from figure~\ref{fig:spacetime}a), 
and at position $x\approx 190$, remains frozen until $t^{*}\simeq 6.34\times10^{7}$, 
apart from fluctuations of its edges,
and then merges with the jam ahead of it (at $x\approx 195$) in only about $40$ time units:
first the backward jam opens up, 
then its fragments advance individually and rapidly until they are absorbed by the forward jam. 
see figure~\ref{fig:spacetime}c. 
The long-time dynamics thus consists of long waiting periods interrupted by short activated events.
This picture will motivate the effective model of section~\ref{sec:eff}.

%======================================================================================================================%%
\begin{figure}[t]
  \centering
  \includegraphics[width=\textwidth]{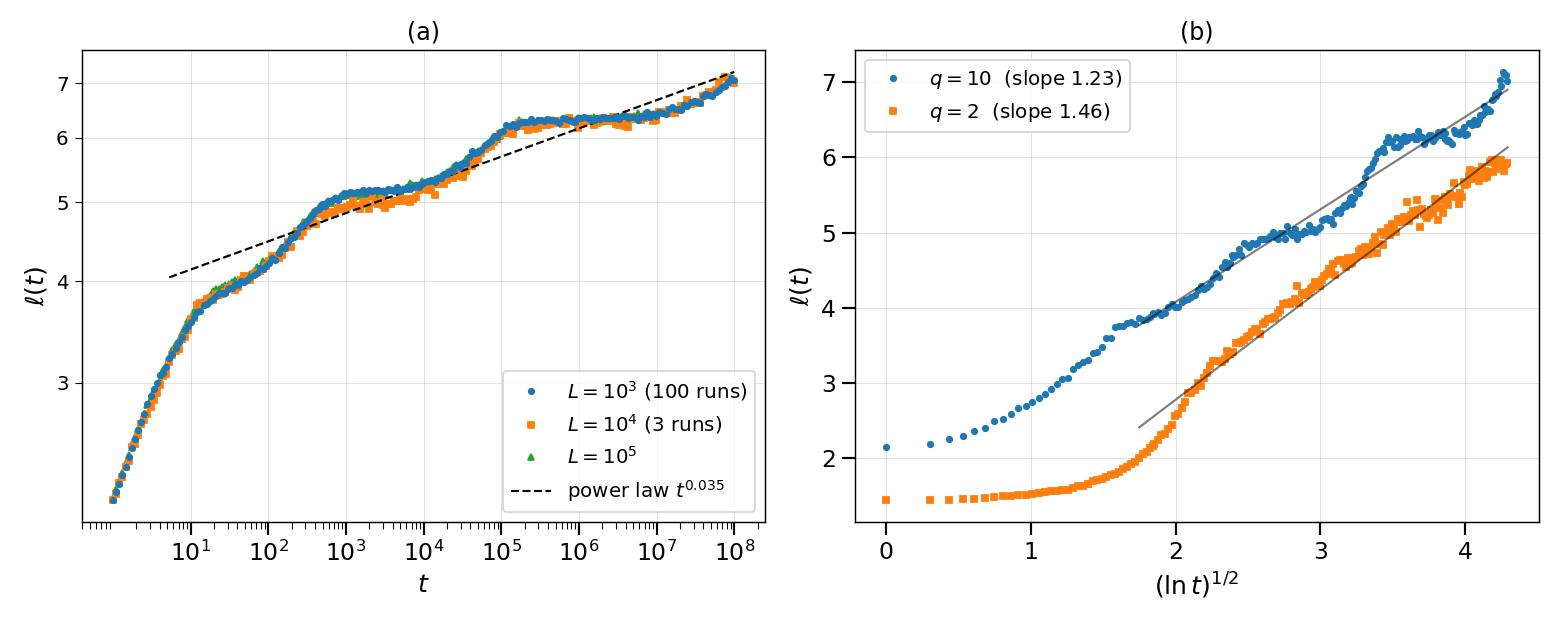}
  \caption[fig2]{(a) 
  Coarsening length $\ell(t)$ for three system sizes ($q=10$, $\rho=1/4$;
  {$L=10^3$ up to $t=10^8$, averaged over 100 runs, $L=10^4$ up to $t=10^8$, averaged over three runs,}
  and $L=10^5$ up to $t=10^7$): the data are
  size-independent and clearly not a power law (the dashed line is an attempt to guide the eye and to illustrate
  the shortcoming of a power-law fit). 
  (b) $\ell(t)$ over against $(\ln t)^{1/2}$ for two values of the bias (and $L=10^4$). 
  The asymptotic straight lines (full curves)   give the fitted law $\ell(t) \sim(\ln t)^{1/2}$.}
  \label{fig:coarsening}
\end{figure}
%======================================================================================================================%%

This is further underscored by the time-dependence of the coarsening length $\ell(t)$, eq.~(\ref{eq:ell}), 
as it is shown in figure~\ref{fig:coarsening}a, for the specific choice $q=10$. 
The various symbols represent different sizes of the ring and the data collapse of these curves provides evidence 
that the coarsening length is system-size independent for the chosen parameters. 
When considering the temporal behaviour, 
we observe an initial rapid increase which by figure~\ref{fig:spacetime}a can be
identified with the regime where individual biased motion of particles occurs, so that we expect $\ell(t)\sim t$. 
Then we observe a remarkable slow-down, which is still independent of the system size even at large times.
For example, from figure~\ref{fig:coarsening}a we find for the three sizes $L=10^3$, $10^4$ and $10^5$ a clear data collapse which shows that the slowing-down of the dynamics is not a finite-size effect 
%%<H je crois que le detail de la discussion n'est pas reellement necessaire, mais je laisse le texte en commentaire
%%
%see that $\ell\simeq 6.0$ at $t=10^5$ for \gruen{all sizes $L=10^3$, $10^4$ and $10^5$}, 
%which once more illustrates that this slow-down is not a
%finite-size effect. \gruen{Even at the largest times, the data for $L=10^3$ (averaged over 100 runs) and $L=10^4$
%coincide within their statistical errors, e.g. $\ell=6.99(9)$ and $7.01(3)$ at $t=10^8$, so that no finite-size
%effects are visible for $L\geq10^3$ in the time range considered.} 
%%
Therefore, the bulk coarsening in the {\sc gsz}-model has slowed down so much that $\ell(t)$ grows by less
than a factor of $4$ while the time $t$ is varied over eight decades.
If one would try to render this as a power-law growth $\ell(t)\sim t^{1/z}$, 
the effective dynamic exponent $z_{\rm eff}$ as measured via the local exponent 
$z_{\rm eff}^{-1} = \mathrm{d}\ln\ell(t)/\mathrm{d}\ln t$ decreases steadily towards zero, which means that the
effective dynamical exponent diverges, $z_{\rm eff}\to\infty$. The dashed line in figure~\ref{fig:coarsening}a 
shows the result of such an attempted fit with already an enormously large value $z_{\rm eff}\approx 32$
in the time-interval considered. 
In addition to the overall slow growth, the length $\ell(t)$ also shows some superposed (probably logarithmic) 
oscillations. This looks a little reminiscent to what occurs in systems with a discrete scale-invariance, for example
in the dynamics of many-body systems on a fractal substrate \cite{Jens91,Naka94,Such06,Lee08,Bab08,Bab09,Argo15}. 
This reminiscence suggests that it might be helpful to
concentrate first on elucidating the behaviour of the smooth enveloppe \cite{Shau85a,Shau85b,Henk26}, 
where one has averaged over these additional oscillations and to leave the understanding of these oscillations 
to a more late stage of investigations. 
We shall follow this idea and mainly focus on the behaviour of the enveloppes, 
e.g. for observables such as the length scale $\ell(t)$, 
and only occasionally come back to the behaviour of the super-imposed oscillations. 
Doing so, the numerical 
data for the envelope turns out to be well-described, instead of a power-law, by the logarithmic law
\begin{equation}
  \ell(t)\sim(\ln t)^{1/\psi},
  \label{eq:sqrtlog}
\end{equation}
This is reminiscent of growth laws in disordered systems with activated dynamics and where $\psi$ is the 
barrier exponent \cite{Huse85,Henk10}. 
%\ROT{\tt ici, peut-\^etre encore un commentaire bref en relation avec $\psi\approx\frac{1}{3}$ dans \cite{Gros25}. 
%Je te laisse voir. } 
Numerical evidence in our model suggests $\psi \approx 2$, see
Fig.~\ref{fig:coarsening}b, independently of the value of $q$.
Here, the straight lines are fits according to (\ref{eq:sqrtlog}).
The exponent $\psi$ will be derived analytically in section~\ref{sec:eff}.
On the other hand, the value of $q$ (growth laws for $q=2$ and $q=10$
are indicated in figure~\ref{fig:coarsening}b) affects the amplitude,
i.e. the prefactor multiplying $(\ln t)^{1/2}$ in the growth law.

%%%%%%%%%%%%%%%%%%%%%%%%%%%%%%%%%%%%%%%%%%%%%%%%%%%%%%%%%%%%%%%%%%%%%%%%%%%%%%%%%%%%%%%%%%%%%%%%%%%%%%%%%%%%%%%%%%%%%%%%%
\section{Ageing} \label{sec:3} 
%%%%%%%%%%%%%%%%%%%%%%%%%%%%%%%%%%%%%%%%%%%%%%%%%%%%%%%%%%%%%%%%%%%%%%%%%%%%%%%%%%%%%%%%%%%%%%%%%%%%%%%%%%%%%%%%%%%%%%%%%

The derivation of the growth law (\ref{eq:sqrtlog}) in section~\ref{sec:eff} 
will be preceded by a more detailed study of the ageing behaviour. 

\subsection{Auto-correlator}

%=================================================================================================================%%
\begin{figure}[t]
  \centering
  \includegraphics[width=\textwidth]{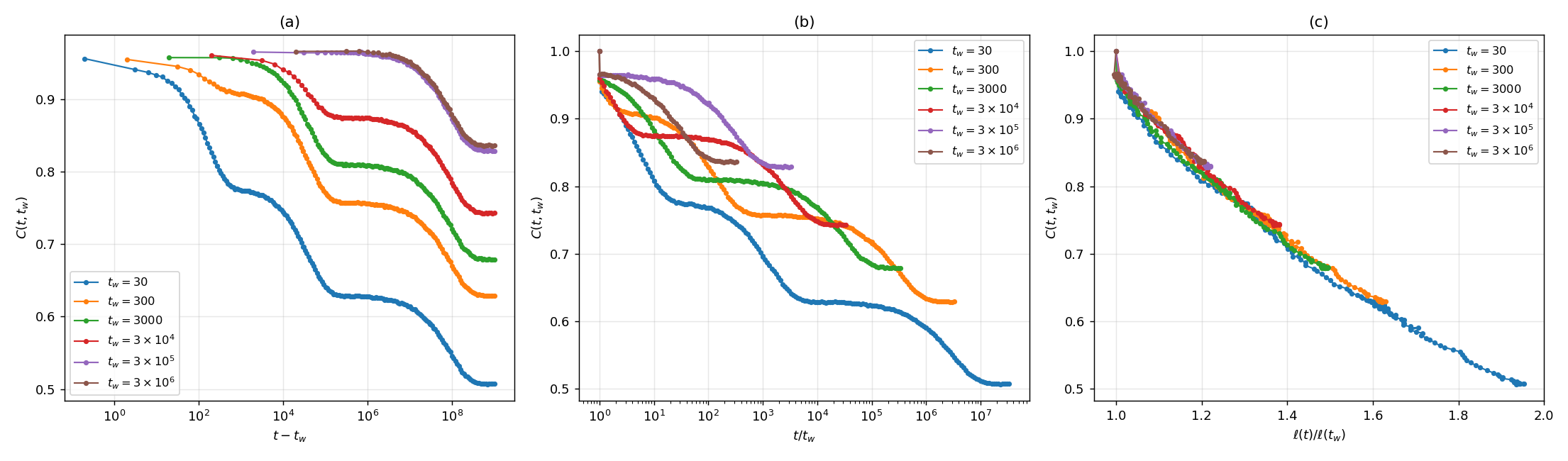}
  \caption[fig3]{Ageing of $C(t,\tw)$ (with the choice $q=10$, $L=10^4$, $\rho=1/4$, averaged over {30} runs;
  waiting times $\tw=30,300,\ldots,3\times10^6$ from bottom to top).
  (a) $C(t,\tw)$ over against $t-t_w$. This illustrates the slow dynamics and,  since the auto-correlator 
  depends not only on $t-\tw$ for different values of $\tw$ (distinct curves depend on $\tw$), 
  there is no time-translation-invariance. 
  (b) An attempt to test for simple ageing $\mathcal{F}(t/\tw)$ does not lead to a data collapse.  
  (c) Scaling with the coarsening-length ratio  $\ell(t)/\ell(\tw)$ achieves a data collapse for all waiting times.}
  \label{fig:aging}
\end{figure}
%=================================================================================================================%%
In figure~\ref{fig:aging}a, the auto-correlator $C(t,\tw)$ is shown over against the time difference $\tau = t-\tw$. 
After a rapid initial drop, the relaxation process goes on more slowly and following \cite{Stru78,Henk10} 
we observe the following generic features.
First, the dynamics is a slow one, since with increasing waiting time $\tw$, 
the decay of the auto-correlator proceeds more slowly. 
This is evidenced since for increasing values of $\tw$, the respective curves in the plot move up and the right. 
Second, time-translation-invariance is broken, since there is a distinct curve for each value of $\tw$, 
so that the auto-correlator $C(t,\tw)$ does not only depend on the time difference $\tau=t-\tw$. 
Third, we must consider the kind of dynamical scaling. In figure~\ref{fig:aging}b, we carry out a test 
for conventional simple ageing by replotting the auto-correlator over against the ratio $t/\tw$. Clearly, there is 
no data collapse and hence no simple ageing. But if we replot, as in figure~\ref{fig:aging}c the same data
over against $\ell(t)/\ell(\tw)=\bigl(\frac{\ln t}{\ln\tw}\bigr)^{1/2}$, a clear data collapse is achieved. 
%%\ROT{\tt \'eventuellement comparaison avec \cite{Gros25}.}
In view of the long-time logarithmic behaviour (\ref{eq:sqrtlog}) this situation will be referred to as
{\em logarithmic ageing}. Indeed, the natural variable for a coarsening system is the ratio of
coarsening lengths, and leads to the master curve  
\begin{equation}
  C(t,\tw)\simeq\mathcal{F}\!\left(\frac{\ell(t)}{\ell(\tw)}\right)
  =\mathcal{F}\!\left[\left(\frac{\ln t}{\ln\tw}\right)^{1/2}\right]
  \label{eq:aging}
\end{equation}
with a scaling function $\cal F$, whose 
scaling is controlled by $\ln t/\ln\tw$ rather than by $t/\tw$.

\subsection{Plateau-height scaling}

The range of arguments of the scaling function $\cal F$ in figure~\ref{fig:aging}c is too small to
reliably extract information on its asymptotic behaviour. But we observe in figure~\ref{fig:aging}a, that
for several values of $\tau=t-\tw$, especially for larger ones, 
the auto-correlator saturates at plateaus $C_{\infty}=C_{\infty}(\tw)$ 
whose value increases with $\tw$. 
Since the simulations extend up to $t=10^9$, two successive plateaus with heights 
$C_{\infty}^{(2,3)}(\tw)$ are clearly visible\footnote{A first plateau $C_{\infty}^{(1)}$ around $t\approx 10^3$ 
is disregarded since not yet fully formed for larger waiting times.} for each waiting time:
we shall focus on the one around $t\approx 10^6$, and another one which sets in for $t\gtrsim 3\times 10^8$.

The following comparison with systems undergoing simple ageing suggests a possibility to exploit this behaviour. 
Therein, such saturations occur on lattices of finite size $L$, namely for observation times $t$ so large that
the length $\ell(t)\sim N$ saturates. In general it is known \cite{Henk25c} that for $y=\ell(t)/\ell(\tw)\gg 1$, 
one has asymptotically ${\cal F}(y)\sim y^{-\lambda}$, where $\lambda$ is the auto-correlation exponent \cite{Huse89}.  
Then, for a fixed lattice size $L$, the plateau height scales as 
$C_{\infty}={\cal F}\bigl(\frac{L}{\ell(\tw)}\bigr)\sim \ell(\tw)^{\lambda}\sim \tw^{\lambda/z}$. This can be 
formally derived for simple ageing and several tests in analytically solvable models are available \cite{Henk25c}. 
Recently, the technique has been studied in detail for the $2D$ Glauber-Ising model quenched to $T<T_c$ \cite{Wark26}. 
Therein, since on a discrete lattice the $2D$ Glauber-Ising model may have several meta-stable states 
\cite{Barr09,Olej12}, two distinct plateaus for the auto-correlator exist; 
yet their respective heights both scale in the same way with the 
waiting time $\tw$ or the system size $L$, respectively \cite{Wark26}.

%=================================================================================================================%%
\begin{figure}[t]
  \centering
 \includegraphics[width=1\linewidth]{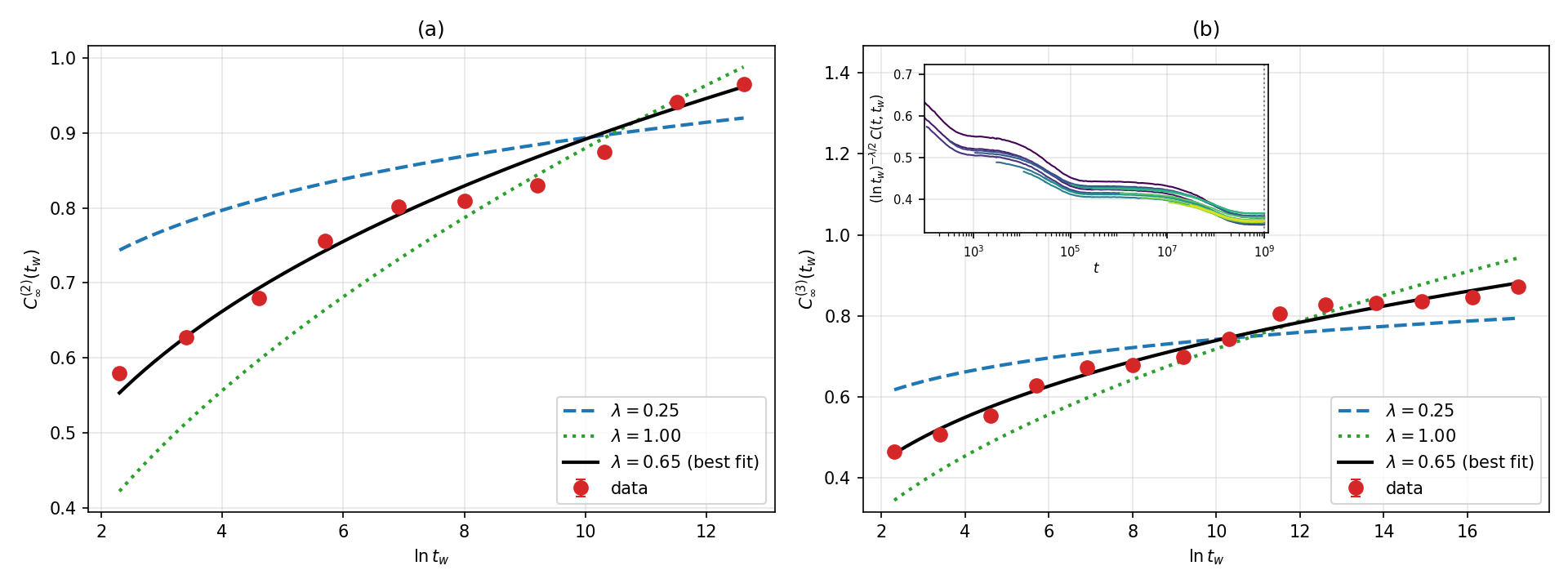}
  \caption{Scaling of the plateau height $C_{\infty}^{(i)}$, $i=2,3$, with the waiting time $\tw$ 
  ($q=10$, $L=10^4$, $\rho=1/4$, averaged over {30} runs; the error bars give the standard error over the runs):
  (a) $t_{\rm sat}=10^6$, with $\tw=10,30,100,\ldots,3\times10^5$, and 
  (b) $t_{\rm sat}=10^9$, with $\tw=10,30,100,\ldots,3\times10^7$.
  The full lines are the best fits of (\ref{eq:plateau-height}), with $\lambda={0.650(32)}$ in (a) 
  and $\lambda={0.646(26)}$ in (b).
  The dashed and dotted lines show the trial values $\lambda=0.25$ and $\lambda=1$, each with its own fitted amplitude.
  {Inset of (b): rescaled auto-correlator $(\ln\tw)^{-\lambda/2}\,C(t,\tw)$ versus $t$ for all
  $\tw=10,\ldots,3\times10^7$ (colour from dark to light), 
  with $\lambda=0.646$; the dotted vertical line marks $t=10^9$.}
  }
  \label{fig:plateau}
\end{figure}
%=================================================================================================================%%

This idea will now be adapted\footnote{The auto-correlation exponent $\lambda$ 
and the asymptotic power-law behaviour of 
non-equilibrium scaling functions were introduced first for spin glasses \cite{Huse89,Bouc92}. 
The results of the formal derivation from simple ageing \cite{Henk25c} should generalise to logarithmic ageing by 
taking the limit $z\to\infty$.} to the logarithmic ageing in the {\sc gsz}-model. 
In doing so, we use as an inspiration that in the $2D$ Glauber-Ising the two plateau heights 
show the same scaling with the waiting time $\tw$. In our
experimental extension of the technique to the {\sc gsz}-model we admit an analogous identity of the scaling of the 
heights $C_{\infty}^{(i)}$ of the different plateaus, $i=1,2,3,\ldots$, 
although we expect in principle an infinity of them and not only two.
In order to extract the plateau heights, we choose observation times $t$ which lie on one of the plateaus
of figure~\ref{fig:aging}a, for all waiting times $\tw<t$ considered.
If one may assume that ${\cal F}(y)\sim y^{-\lambda}$ for $y\gg 1$, 
and considering such values of time, say $t_{\rm sat}$, 
that the auto-correlator $C(t_{\rm sat},\tw)$ has a plateau (see figure~\ref{fig:aging}a), 
one may admit that the length scale $\ell(t_{\rm sat})$ will saturate for such times. 
Although finite-size effects are not an issue here, 
the saturation which comes from the presence of meta-stable states, see figure~\ref{fig:spacetime},
takes over their r\^ole. Then the plateau height becomes, with $t_{\rm sat}$ being kept fixed
\BEQ \label{eq:plateau-height}
C_{\infty} = {\cal F}\left( \frac{\ell(t_{\rm sat})}{\ell(\tw)}\right) \sim {\ell(\tw)}^{\lambda} 
\sim \bigl(\ln \tw\bigr)^{\lambda/2}
\EEQ
and where in the last step we recalled (\ref{eq:sqrtlog}) with $\psi=2$. 

In figure~\ref{fig:plateau}, we show the results of such a numerical experiment, for the two observation
times $t_{\rm sat}=10^6$ and $t_{\rm sat}=10^9$. Both lie on a plateau: for each waiting time, $C(t,\tw)$ changes by
at most $0.005$ when $t$ varies by a factor three around $10^6$, or between $3\times10^8$ and $10^9$.
The two observation times therefore probe two distinct meta-stable states of the {\sc gsz}-model. 
Since we are in a regime where finite-size effects are not notable, we can only study 
the evolution of the plateau height $C_{\infty}^{(i)}(\tw)$ with the waiting time $\tw$, for $i=2,3$. 
Clearly, the available data show a systematic increase with increasing values of $\tw$, for both plateaus.
Using the phenomenological scheme (\ref{eq:plateau-height}), we obtain the fitted estimates
$\lambda={0.650(32)}$ for $C_{\infty}^{(2)}$ around $t_{\rm sat}=10^6$
and $\lambda={0.646(26)}$ for $C_{\infty}^{(3)}$ around $t_{\rm sat}=10^9$.
These estimates are based on 30 independent runs. The run-to-run scatter of $\lambda$ alone would give a
statistical uncertainty of only about $0.007$; the quoted uncertainties are dominated by the systematic deviations
of the data from the pure form (\ref{eq:plateau-height}). 
The inset of figure~\ref{fig:plateau}b shows the rescaled auto-correlator $(\ln\tw)^{-\lambda/2}\,C(t,\tw)$
as a function of $t$. The curves for all waiting times collapse, with a relative scatter of about $2.5\%$ (compared with
about $16\%$ for $C(t,\tw)$ itself), and this holds not only at $t_{\rm sat}$ but for all $t\gg\tw$, between and on the
plateaus. This is expected if the envelope behaves indeed asymptotically as ${\cal F}(y)\sim y^{-\lambda}$.
%, since then the $\tw$-dependence factorises,
%$C(t,\tw)\simeq\ell(\tw)^{\lambda}\,\ell(t)^{-\lambda}$.}
The two estimates agree within their uncertainties: as for the $2D$ Glauber-Ising model \cite{Wark26},
the heights of the distinct plateaus scale in the same way with the waiting time $\tw$.
Combining both, our final estimate of the {effective} auto-correlator exponent is
\BEQ \label{eq:lambda-estimate}
\lambda = {0.65(3)}
\EEQ
%hich seems to represent the data well. 
If one takes trial values away from the estimate (\ref{eq:lambda-estimate}),  
for example $\lambda=0.25$ and $\lambda=1$ in figure~\ref{fig:plateau}, 
we see that they are clearly excluded by the data. This gives the rough bounds $0.25 <\lambda<1$.  
In principle, estimates of $\lambda$ might be used to distinguish dynamical universality classes, 
e.g. \cite{Cugl03,Henk10}, 
a topic not yet strongly developed in thermally activated dynamics.

%%%%%%%%%%%%%%%%%%%%%%%%%%%%%%%%%%%%%%%%%%%%%%%%%%%%%%%%%%%%%%%%%%%%%%%%%%%%%%%%%%%%%%%%%%%%%%%%%%%%%%%%%%%%%%%%%%%%%%%%%
\section{Effective coalescence model}
\label{sec:eff}
%%%%%%%%%%%%%%%%%%%%%%%%%%%%%%%%%%%%%%%%%%%%%%%%%%%%%%%%%%%%%%%%%%%%%%%%%%%%%%%%%%%%%%%%%%%%%%%%%%%%%%%%%%%%%%%%%%%%%%%%%

The coarsening length varies over too small a range to fix the exponent in
\eqref{eq:sqrtlog} from the growth curve alone. We therefore turn to an
effective description suggested by Fig.~\ref{fig:spacetime}, in which the
long-time dynamics is a slow coalescence of jams. 
Each jam is represented by a
composite particle carrying a mass $m$ equal to its number of constituent particles, and
placed on a line. 
For technical reasons (see below), for each jam of $m$ sites, we assume in this effective model that 
there will also be $m$ empty sites, to the left of the jam. 
This is possible since we work in the regime of density smaller than a half.
A jam of mass $m_1$ located to the left of a jam of mass $m_2$
merges with it to form a new (jam) particle of mass $m_1+m_2$
at a rate $\Gamma(m_1)$ that we now estimate. Only the mass $m_1$ of the left (moving)
jam affects this rate, because the merging is controlled by the collective rearrangement of
that jam.

\subsection{Merging rate}
\label{sec:merging_rate}

\begin{figure}[t]
  \centering
  \includegraphics[width=\textwidth]{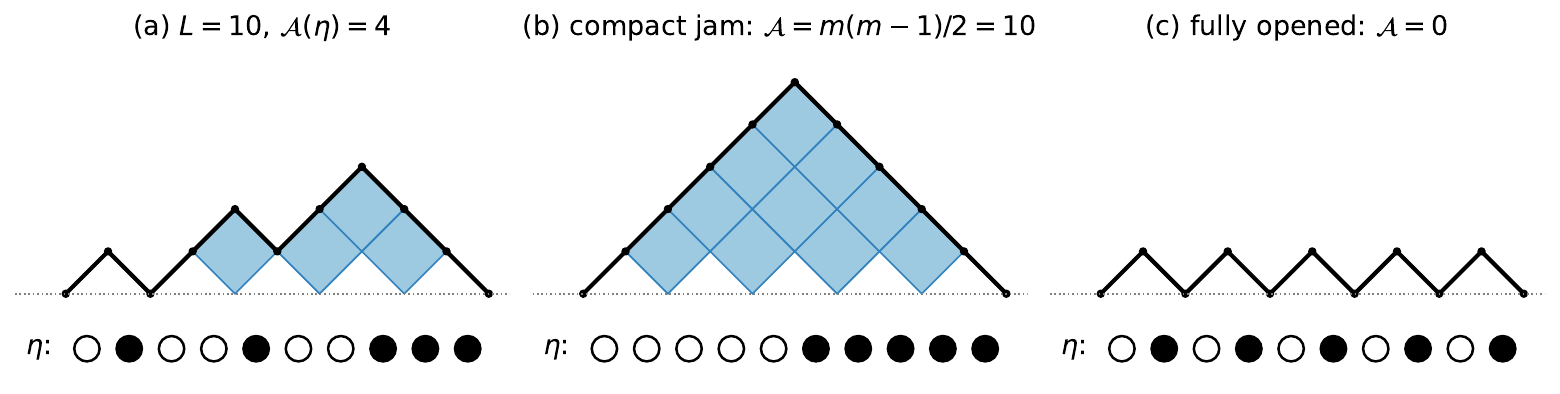}
  \caption{Height representation of half-filled ring configurations
  (modified after figure~2 of \cite{SZmixed}): an empty site (open circle)
  is an upward step, a particle (full circle) a downward step, and
  $\mathcal A(\eta)$ is the number of shaded squares under the path,
  which determines the stationary weight
  $\pi(\eta)\sim q^{\mathcal A(\eta)}$.
  (a) A configuration of $L=10$ sites with $\mathcal A=4$.
  (b) The compact jam $0^m1^m$ of mass $m=5$ maximises the area,
  $\mathcal A=\demi m(m-1)=10$.
  (c) The fully opened, alternating configuration has $\mathcal A=0$.}
  \label{fig:area}
\end{figure}

A compact jam cannot translate rigidly, because its leading particle is frozen:
a forward hop requires the site behind it to be empty, whereas this site is
occupied inside the jam. The jam can advance only by first opening up.
To estimate the time required for this collective rearrangement, we consider
an auxiliary opening problem: a compact block of $m$ particles on a ring of
$2m$ sites. At half filling, $\rho=\demi$, the dynamics is reversible
within each of its two communicating classes, and the stationary measure
is known in closed form~\cite[eq.~(2.2)]{SZmixed}. Within either class,
\begin{equation}
  \pi(\eta)=\frac{q^{\mathcal A(\eta)}}{Z_m(q)},
  \label{eq:measure}
\end{equation}
where $\mathcal A(\eta)$ is the shaded area associated with the height
profile of $\eta$, see figure~\ref{fig:area}, and $Z_m(q)$ is the partition function. This normalisation is obtained
from area-weighted Dyck paths with the appropriate cyclic multiplicities.

In this height representation~\cite{SZmixed}, each empty site is an upward
step and each particle a downward step of the path. After a cyclic rotation
such that the path starts at a minimum, a half-filled configuration becomes
a Dyck path  \cite{Hilt91}, and $\mathcal A(\eta)$ is the number of complete squares between
the path and its baseline, see figure~\ref{fig:area}a. A forward jump
increases $\mathcal A$ by one, while a backward jump decreases it by one.
In the convention of Ref.~\cite{SZmixed}, $\mathcal A(\eta)$ is the energy
associated with the configuration. For $q>1$, configurations with larger
energy have larger stationary weights.

The compact block \emph{maximises} the area,
\begin{equation}
  \mathcal{A}(\eta_{\rm compact})=\mathcal =1+2+\cdots+(m-1)
  =\frac{m(m-1)}{2}
  %=:A_m\simeq\frac{m^2}{2},
  \label{eq:area}
\end{equation}
and therefore has maximal stationary weight for $q>1$, whereas the fully
opened (alternating) configuration has $\mathcal{A}(\eta_{\rm alter})=0$
(figures~\ref{fig:area}b and~\ref{fig:area}c).
Opening the jam requires a net decrease of the energy by ${\cal A}(m)$.
Since the bias $q>1$ favours moves that increase the energy, this
rearrangement is strongly suppressed. The stationary-weight ratio between
the alternating and compact configurations, $q^{-{\cal A}(m)}$, suggests the
corresponding activated timescale.

To use this mechanism in the effective coalescence model, we assume that
opening controls the merging time: the subsequent transport and absorption
are fast on this scale, and the surrounding gaps and jams do not change
the leading quadratic barrier. We therefore approximate the merging rate by
an Arrhenius-like equation
\begin{equation}
  \boxed{\;
  \Gamma(m) 
  \sim \frac{\pi(\eta_{\rm alter})}{\pi(\eta_{\rm compact})}
  \simeq \Gamma_0(q)\,q^{-m(m-1)/2}
  =\Gamma_0(q)\,
  \exp\!\left[-\tfrac12(\ln q)m^2+{\rm O}(m)\right].
  \;}
  \label{eq:rate}
\end{equation}
Here $\Gamma_0(q)$ is a phenomenological attempt frequency. Taking it to be
independent of $m$ is a simplification of the effective model. The quadratic
barrier can be established for the auxiliary opening problem, as shown below.

%======================================================================================================================%%
%======================================================================================================================%%

We now examine the auxiliary opening problem quantitatively. Starting from
the compact configuration $1^m0^m$ on the ring of $2m$ sites, we stop the
dynamics when an alternating configuration is first reached. Only one of
the two alternating configurations belongs to the communicating class of
the initial state. We denote the mean first-passage time by $\tau_m$.
For a general initial configuration $\eta$, let $\tau(\eta)$ be the mean
remaining time to reach the alternating state. If $r(\eta,\xi)$ denotes
the transition rate from $\eta$ to $\xi$, conditioning on the first jump gives
\begin{equation}
  \sum_{\xi}r(\eta,\xi)
  \bigl[\tau(\eta)-\tau(\xi)\bigr]=1
  \label{eq:mfpt_backward}
\end{equation}
for every non-alternating configuration, with $\tau=0$ at the target.
These equations form a finite linear system, whose solution evaluated at
the compact configuration, on a ring of $2m$ sites, gives $\tau_m$.

%======================================================================================================================%%
\begin{figure}[t]
  \centering
  \includegraphics[width=\textwidth]{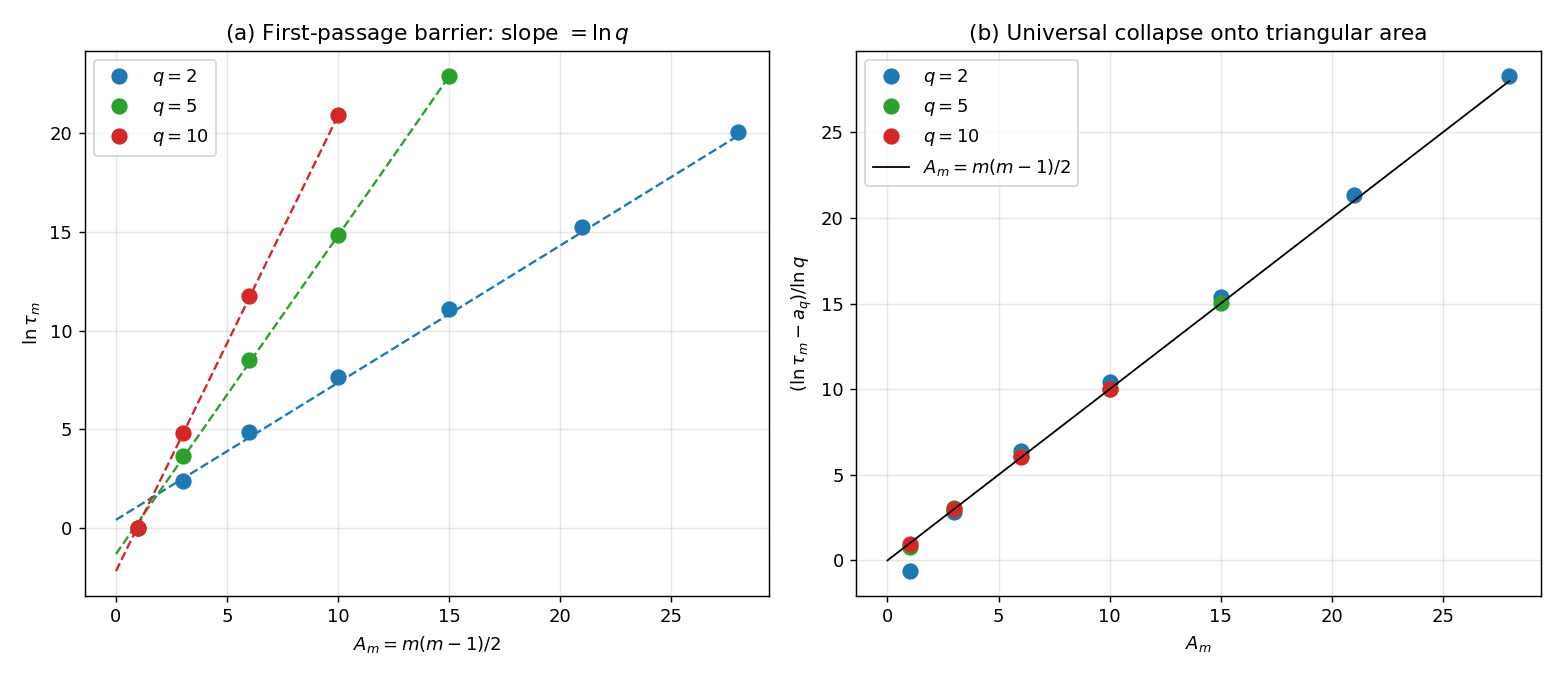}  %% sans le panneau (c), qui reprenait la figure 2b
  \caption[fig5]{Exact first-passage confirmation of the merging rate \eqref{eq:rate}.
  (a) $\ln\tau_m$ versus the triangular area $A_m=m(m-1)/2$; dashed lines have
  the predicted slope $\ln q$. (b) After removing the intercept and dividing by
  $\ln q$, the three biases collapse onto $A_m$.}
  \label{fig:barrier}
\end{figure}
%======================================================================================================================%%

Using the reversible stationary weights, in the appendix we establish upper and lower bounds on
$\tau_m$. Together with the partition-function asymptotics of
Ref.~\cite{SZmixed}, these imply
\begin{equation}
  \ln\tau_m=(\ln q)\,\frac{m(m-1)}{2}+{\rm O}_q(1),
  \qquad m\to\infty,\quad q>1\ \text{fixed}.
  \label{eq:mfpt}
\end{equation}
The correction is bounded in $m$ at fixed $q$, but need not be an exactly
constant intercept. The finite-size values obtained from the backward
equation are consistent with the leading slope $\ln q$ for $q=2,5,10$
(Fig.~\ref{fig:barrier}a). Subtracting a fitted intercept and dividing by
$\ln q$ illustrates their common leading dependence on the triangular area
$m(m-1)/2$ (Fig.~\ref{fig:barrier}b).

As an independent check, we simulate trajectories of the same auxiliary
ring, starting from the compact configuration and recording the time of
the first visit to the alternating state. Averaging these first-passage
times over independent trajectories gives estimates of $\tau_m$ that agree
with the backward-equation results within $1$--$2\%$.

\subsection{Coarsening law}

In the coalescence model the merging rate \eqref{eq:rate}  falls
super-exponentially with mass, so light jams merge quickly and heavy
jams are effectively frozen. By time $t$, jams with
$\Gamma(m)t\gg1$ have typically been absorbed. The characteristic
mass of jams undergoing rearrangement therefore satisfies
$\Gamma(m)t\sim1$, or
{$\tfrac12(\ln q)\,m(m-1)\simeq\ln[\Gamma_0(q)t]$}.
Assuming that the mean jam mass and the measured coarsening length
grow proportionally to this activation scale gives asymptotically for large times
\begin{equation}
  \ell(t)\sim
  \left(\frac{2\ln[\Gamma_0(q)t]}{\ln q}\right)^{1/2}
  \sim(\ln t)^{1/2},
  \qquad q>1\ \text{fixed}.
  \label{eq:ell_final}
\end{equation}
This reproduces the measured growth law \eqref{eq:sqrtlog} of the enveloppe 
with barrier exponent $\psi=2$. 
Also, it has the same kind of time-dependence as in the activated dynamics of 
disordered systems \cite{Huse85,Cate00,Arce22,Vinc24}. 
The proportionality factor between
the activation scale and the mean mass is not determined by our
opening-time calculation and may depend on $q$ and the density.
{Since the barrier also contains a term linear in $m$, the solution of
$\tfrac12(\ln q)\,m(m-1)=\ln[\Gamma_0(q)t]$ is
$m\simeq\demi+\bigl(2\ln[\Gamma_0(q)t]/\ln q\bigr)^{1/2}$ for large $t$, i.e. the growth law contains an
additive constant. This motivates the intercept in the fit (\ref{eq:jam_mass_fit}) below.}

\begin{figure}[t]
  \centering
  \includegraphics[width=0.85\linewidth]{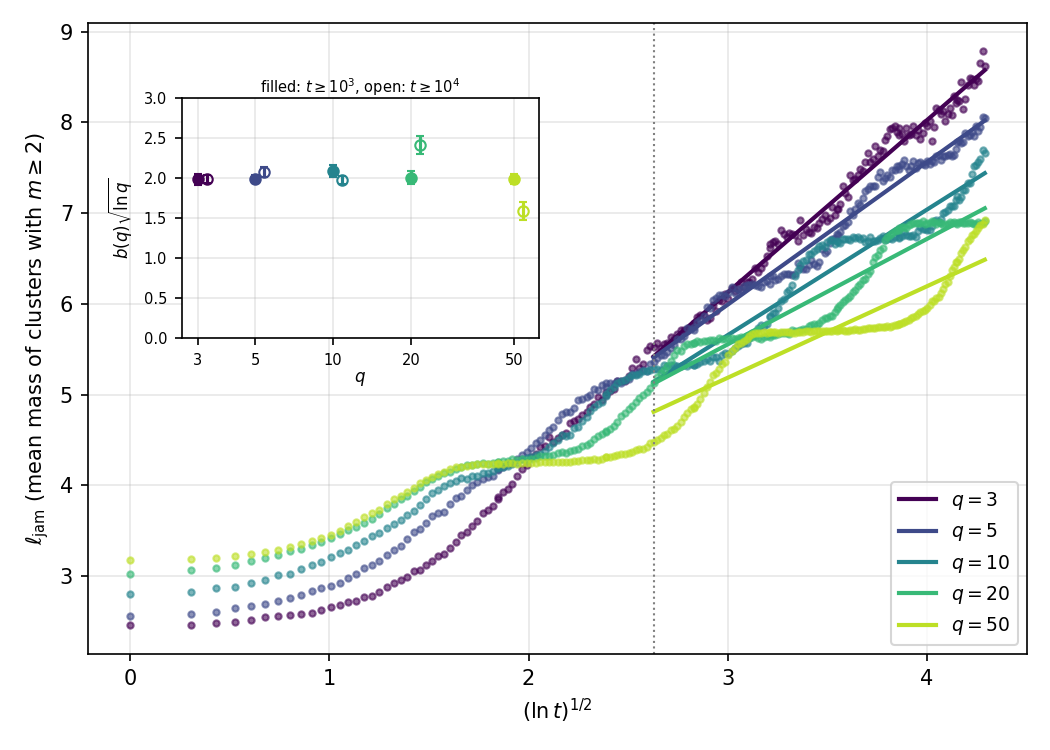}
  \caption{Mean jam mass $\ell_{\rm jam}$, defined as the mean
    mass of occupied clusters with $m\geq2$, versus
    $(\ln t)^{1/2}$ for $q=3,5,10,20,50$
    ($L=10^4$, $\rho=1/4$, averaged over three runs).
    Solid lines are fits to
    $\ell_{\rm jam}=a(q)+b(q)\sqrt{\ln t\,}$ for $t\geq10^3$,
    with both coefficients fitted freely.
    The dotted vertical line marks $t=10^3$.
    Inset: rescaled slopes $b(q)\sqrt{\ln q\,}$ obtained with
    lower fitting cut-offs $10^3$ (filled symbols) and $10^4$
    (open symbols for clarity slightly shifted to the right).
    %%Mh c'est comme tu veux, mais je ne crois pas necessaire d'etre si detaille 
    %\gruen{; the error bars are standard errors over the three runs, each fitted separately}.
    Their approximate $q$-independence supports
    $b(q)\simeq 2(\ln q)^{-1/2}$, with appreciable
    fitting-window dependence at stronger bias.}
  
  \label{fig:qscan}
\end{figure}

To examine the bias-dependence, we measure the mean jam mass
$\ell_{\rm jam}(t)$, restricting the average to occupied clusters
with mass $m\geq2$. This differs from $\ell(t)=n/N_{\rm cl}(t)$,
which includes isolated particles.
{Isolated particles are not jams but particles travelling between them, and their fraction
depends strongly on $q$: at $t=10^8$ they make up about $5\%$ of the particles for $q=2$, but only $0.2\%$ for
$q=50$. Counting them as clusters of mass one lowers $n/N_{\rm cl}$ most for small $q$, which is why in
figure~\ref{fig:coarsening}b the data for $q=2$ lie below those for $q=10$.}
Figure~\ref{fig:qscan} shows $\ell_{\rm jam}$ against
$(\ln t)^{1/2}$ for $q=3,5,10,20,50$. 
For large enough times and concentrating on the envelopes, the curves exhibit an
approximately linear overall trend, with superposed plateaus
that become more pronounced at stronger bias. As a basis for our fits, we use
\begin{equation}
  \ell_{\rm jam}(t)\simeq a(q)+b(q)\sqrt{\ln t\,},
  \label{eq:jam_mass_fit}
\end{equation}
with both the intercept and the slope fitted freely for each bias.
We do not attempt to capture the behaviour of
the oscillations around the envelopes, but for the obvious observation that their amplitude strongly increases with $q$. 

If the proportionality factor relating the envelopes of the mean jam mass to the
activation scale is approximately independent of $q$, the argument
above suggests $b(q)\sim (\ln q)^{-1/2}$.
The inset of Fig.~\ref{fig:qscan} tests this dependence by plotting
$b(q)\sqrt{\ln q\,}$. For fits starting at $t=10^3$, the rescaled
slopes remain close to $2$ across the biases considered: we find 
$b(q)\sqrt{\ln q\,}=1.99(6),\,1.99(5),\,2.10(8),\,
2.01(8),\,1.99(7)$ for $q=3,5,10,20,50$, respectively.
Changing the lower fitting cut-off to $10^4$ has a relatively
small effect for $q=3,5,10$, but produces substantial shifts
for $q=20,50$, where the plateaus are most pronounced.
Our results therefore provide approximate support for the proposed
bias dependence, while showing that the extraction of an
asymptotic amplitude remains sensitive to the fitting window.
The numerical prefactor near $2$ is empirical and is not fixed
by our opening-time calculation.\footnote{For weak bias the prediction fails: 
we find $b\sqrt{\ln q\,}\simeq1.0$ and $1.6$ for $q=1.5$ and $q=2$.
There the barriers $q^{m(m-1)/2}$ of the lightest jams are of order unity, so that their dissolution is not an
activated process, and the asymptotic regime of the coalescence model is not reached for $t\leq10^8$.}

%=================================================================
%=================================================================

Finally, combining \eqref{eq:ell_final} with the dynamical-scaling
form \eqref{eq:aging} gives the logarithmic ageing variable
$(\ln t/\ln\tw)^{1/2}$ at large times and fixed bias.
Thus the quadratic opening barrier provides an analytical basis
for the exponent $\psi=2$ within the effective coalescence
description, while the scaling of the autocorrelation additionally
relies on the hypothesis tested in {section~\ref{sec:3}}.

\section{Conclusions} \label{sec:5}
%%%%%%%%%%%%%%%%%%%%%%%%%%%%%%%%%%%%%%%%%%%%%%%%%%%%%%%%%%%%%%%%%%%%%%%%%%%%%%%%%%%%%%%%%%%%%%%%%%%%%%%%%%%%%%%%%%%%%%%%
{Remarkably, in studies of ageing, where the relaxation-time towards the stationary state is formally infinite, 
studies on non-equilibrium dynamics still depend on certain properties of these stationary or meta-stable states. 
For example, in simple ferromagnets without disorder, there are only a finite number of stationary states (in many cases
just two) and relaxation obeys the properties of simple ageing with its characteristic power-law 
$\ell(t)\sim t^{1/z}$ of the growing length scale. 
In spin glasses, with its many minima in the complex free-energy landscape, one rather finds logarithmic ageing with
the length scale $\ell(t) \sim \bigl(\ln t\bigr)^{1/\psi}$. 
The kinetic constraint in the simple kinetic lattice
gas studied here were found to lead to a relaxational behaviour qualitatively analogous to the more complex
spin glasses. 
The technical simplicity of the {\sc gsz}-model under study here  
in particular allowed to identify a further 
simplified effective model where the logarithmic growth law (\ref{eq:sqrtlog}) 
and the barrier exponent $\psi=2$ could be analytically derived, in
good agreement with the conclusions of numerical simulations. We also tried an adaptation of the new method
of plateau-height scaling and estimated the auto-correlation exponent $\lambda={0.65(3)}$ 
with consistent values obtained from two distinct plateaus of the auto-correlator.}

An interesting perspective is to investigate quantum extensions of the
present dynamics. Replacing the stochastic exchanges by coherent hopping
gives, after particle-hole exchange, the local constraint of a
particle-conserving quantum East model. Such models exhibit slow
relaxation, Hilbert-space fragmentation and non-thermal eigenstates
\cite{Brig23,Gang25,Nico26}, while related quantum Fredkin chains display
long-lived metastable regimes \cite{Caus24}.
In the regime studied here, the classical configuration space remains
connected, and ageing arises from a hierarchy of increasingly slow
jam rearrangements. It would therefore be interesting to determine
how coherent hopping modifies this mechanism, and whether quantum
extensions, including those with dissipation, still have logarithmic
coarsening and ageing or develop different forms of long-lived memory.

\section*{Acknowledgements}

 We thank G.M. Sch\"utz and V. Maric for useful discussions. 
This work was supported by the french ANR-PRME UNIOPEN (ANR-22-CE30-0004-01).

%%%%%%%%%%%%%%%%%%%%%%%%%%%%%%%%%%%%%%%%%%%%%%%%%%%%%%%%%%%%%%%%%%%%%%%%%%%%%%%%%%%%%%%%%%%%%%%%%%%%%%%%%%%%%%%%%%%%%%%%%
%% annexe
%%%%%%%%%%%%%%%%%%%%%%%%%%%%%%%%%%%%%%%%%%%%%%%%%%%%%%%%%%%%%%%%%%%%%%%%%%%%%%%%%%%%%%%%%%%%%%%%%%%%%%%%%%%%%%%%%%%%%%%%%

%%%%%%%%%%%%%%%%%%%%%%%%%%%%%%%%%%%%%%%%%%%%%%%%%%%%%%%%%%%%%%%%
%\appendix
\appsektion{Bounds on the opening time of a compact jam}
\label{app:opening_time}
%%%%%%%%%%%%%%%%%%%%%%%%%%%%%%%%%%%%%%%%%%%%%%%%%%%%%%%%%%%%%%%

We consider the auxiliary half-filled ring introduced in
Sec.~\ref{sec:merging_rate}, with $m\geq2$ and fixed $q>1$.
Up to a translation, the initial compact configuration is $0^m1^m$ and
the accessible alternating configuration is $(01)^m$.
We retain the notation $A_m=m(m-1)/2$ and $Z_m(q)$ from the main text.
The purpose of this appendix is to prove
\begin{equation}
 \boxed{\quad
 \frac{Z_m(q)-1}{mq}
 \leq\tau_m
 \leq\frac{Z_m(q)-1}{m(q-1)}\bigl(1-q^{-A_m}\bigr).
 \quad}
 \label{eq:app_opening_bounds}
\end{equation}
All sums below are over the communicating class of the initial state.

\paragraph{1. Lower bound.}
For a general starting configuration $\eta$, denote the mean time to reach
$(01)^m$ by $\tau(\eta)$; thus $\tau(0^m1^m)=\tau_m$ and
$\tau((01)^m)=0$. Let $r(\eta,\xi)$ be the transition rate from
$\eta$ to $\xi$. Conditioning on the first jump gives
\[
 \tau(\eta)=
 \frac{1+\sum_\xi r(\eta,\xi)\tau(\xi)}
      {\sum_\xi r(\eta,\xi)},
 \qquad \eta\neq(01)^m,
\]
where the two contributions represent the mean waiting time before
the first jump and the mean remaining time after it.
Rearranging yields the backward equation
\begin{equation}
 \sum_{\xi}r(\eta,\xi)
 \bigl[\tau(\eta)-\tau(\xi)\bigr]=1,
 \qquad \eta\neq(01)^m.
 \label{eq:app_opening_backward}
\end{equation}
Multiply by the un-normalised stationary weight $q^{\mathcal A(\eta)}$
and sum over all non-alternating configurations. Detailed balance cancels
all transitions between these configurations. The only remaining terms
come from the $m$ immediate predecessors of $(01)^m$. They are even
translates of $0011(01)^{m-2}$, each has area one, and each reaches the
target at rate one. Their mean remaining times are equal by translation
symmetry. Hence
\begin{equation}
 Z_m(q)-1=mq\,\tau\bigl(0011(01)^{m-2}\bigr).
 \label{eq:app_opening_gate}
\end{equation}
Every trajectory from the compact block must pass through one of these
predecessors before reaching the target. Its mean duration is therefore
at least $(Z_m(q)-1)/(mq)$, proving the lower bound.

\paragraph{2. Upper bound.}
We first construct an allowed opening path using only backward hops.
Starting from $0^m1^m$, move the leftmost particle of the compact block
to the left until it forms the first $01$ pair, then repeat with the
remaining block. At a stage with $k$ particles left in that block,
this gives
\begin{equation}
 (01)^{m-k}0^k1^k
 \longrightarrow(01)^{m-k+1}0^{k-1}1^{k-1}
 \label{eq:app_opening_path}
\end{equation}
through $k-1$ allowed rate-one hops. The complete path has $A_m$ hops,
each decreasing the area by one. Denote its configuration of area $j$
by $\eta_j$, so that $\eta_{A_m}=0^m1^m$ and $\eta_0=(01)^m$.
Every non-alternating configuration on this path has exactly one occupied
run of length at least two, and therefore has $m$ distinct even translates.

Consider a step $\eta_j\to\eta_{j-1}$ for which
$\tau(\eta_j)>\tau(\eta_{j-1})$. Multiply the backward
equation~\eqref{eq:app_opening_backward} by $q^{\mathcal A(\eta)}$
and sum only over configurations with
$\tau(\eta)>\tau(\eta_{j-1})$.
The target is excluded. Internal transitions cancel by detailed balance,
and all remaining boundary terms are non-negative. Since $\tau(\eta)$
is invariant under even translations, these boundary terms include all
$m$ translates of the chosen backward step. Each has rate one and
initial weight $q^j$, so
\begin{equation}
 mq^j\bigl[\tau(\eta_j)-\tau(\eta_{j-1})\bigr]
 \leq Z_m(q)-1.
 \label{eq:app_opening_step_bound}
\end{equation}
If the time difference is non-positive, this inequality holds trivially.
Summing the time differences along the path therefore gives
\begin{equation}
 \tau_m\leq\frac{Z_m(q)-1}{m}\sum_{j=1}^{A_m}q^{-j}
 =\frac{Z_m(q)-1}{m(q-1)}\bigl(1-q^{-A_m}\bigr),
\end{equation}
which proves the upper bound.

\paragraph{3. Large-mass behaviour.}
For fixed $q>1$, the partition function satisfies~\cite{SZmixed}
\begin{equation}
 Z_m(q)\simeq
 \frac{m\, q^{A_m}}{\displaystyle\prod_{k=1}^{\infty}(1-q^{-k})}.
 \label{eq:app_opening_partition_asymptotic}
\end{equation}
The product is a positive constant independent of $m$. Substituting into
the two bounds~\eqref{eq:app_opening_bounds} we find 
\begin{equation}
 \boxed{\quad
 \ln\tau_m=A_m\ln q+O_q(1),
 \qquad m\to\infty,\quad q>1\ \text{fixed}.
 \quad}
 \label{eq:app_opening_asymptotic}
\end{equation}
The correction is bounded in $m$ at fixed $q$, but need not be an exactly
constant intercept. This establishes the quadratic barrier for the
auxiliary opening problem. Its use as a merging rate in the many-jam
system relies on the assumption stated in Sec.~\ref{sec:merging_rate}.
%%%%%%%%%%%%%%%%%%%%%%%%%%%%%%%%%%%%%%%%%%%%%%%%%%%%%%%%%%

\end{document}